\documentclass[
    aps,
    prb,
    onecolumn,
    superscriptaddress
]{revtex4-2}

\usepackage{amsmath} 
\usepackage{amssymb} 
\usepackage{braket} 

\usepackage{graphicx} 

\usepackage{longtable} 

\usepackage{tikz}

\usepackage{natbib}

\usepackage{color}

\begin{document}
\title{Giant Cavity-Enhanced Second Harmonic Generation in the Chiral van der Waals Semiconductor AgCrP$_2$Se$_6$ at Room Temperature}

\date{\today}

\author{Simon G. Mitchell}
\email{simonmit@sas.upenn.edu}
\affiliation{
    Department of Physics and Astronomy, 
    University of Pennsylvania, 
    Philadelphia,
    Pennsylvania 19104,
    USA
}
\author{Bumseop Kim}
\affiliation{
    Department of Chemistry, 
    University of Pennsylvania, 
    Philadelphia,
    Pennsylvania 19104,
    USA
}
\author{Ann M. Stettler} 
\author{Victor Vazquez}
\affiliation{
    Department of Physics and Astronomy, 
    University of Pennsylvania, 
    Philadelphia,
    Pennsylvania 19104,
    USA
}
\author{Bonnie Chen} 
\author{Bongjun Choi}
\affiliation{
    Department of Electrical and Systems Engineering, 
    University of Pennsylvania, 
    Philadelphia,
    Pennsylvania 19104,
    USA
}
\author{Zixun Wang} 
\affiliation{
    Department of Chemistry, 
    University of Pennsylvania, 
    Philadelphia,
    Pennsylvania 19104,
    USA
}
\author{Hanyeop Kim} 
\author{Jae Hoon Kim} 
\affiliation{
    Department of Physics, 
    Yonsei University, 
    Seoul, 
    03722 Republic of Korea
}
\author{Michael A. Susner}
\affiliation{
    Foundational Technologies Directorate,
    Air Force Research Laboratory,
    Wright-Patterson Air Force Base, 
    Ohio 45433, 
    USA
}
\author{Deep Jariwala}
\affiliation{
    Department of Electrical and Systems Engineering, 
    University of Pennsylvania, 
    Philadelphia,
    Pennsylvania 19104,
    USA
}
\author{Andrew M. Rappe}
\affiliation{
    Department of Chemistry, 
    University of Pennsylvania, 
    Philadelphia,
    Pennsylvania 19104,
    USA
}
\author{Liang Wu}
\email{liangwu@sas.upenn.edu}
\affiliation{
    Department of Physics and Astronomy, 
    University of Pennsylvania, 
    Philadelphia,
    Pennsylvania 19104,
    USA
}

\begin{abstract}
Second harmonic generation (SHG) in van der Waals semiconductors 
has attracted considerable interest for integrated photonics, 
particularly in materials that remain noncentrosymmetric beyond the monolayer limit. 
However, emerging material candidates are underexplored,
and the evolution of the susceptibility as these systems
are thinned from the bulk to a few atomic layers
remains incompletely understood.
Here, we 
experimentally observe giant room-temperature SHG in thin films
of the chiral van der Waals semiconductor AgCrP$_2$Se$_6$,
with the peak intensity in a 12 nm sample reaching 115 times
that of our GaAs reference.
We find that this is due to cavity enhancement combined with
a strong SHG susceptibility of $\chi_{xxx}=460 \pm 60$ pm/V 
at 800 nm excitation, establishing AgCrP$_2$Se$_6$
as one of the strongest reported bulk nonlinear van der Waals semiconductors
at comparable above-gap excitation energies. 
Further, we develop a framework for thickness-dependent SHG
studies that simultaneously models
cavity enhancement and surface susceptibility
based on the Green's function method of nonlinear optics.
We demonstrate that the primary experimental signature
of surface susceptibility is in samples thinner than 10 nm, where it can explain an anomalously suppressed SHG intensity.
We investigate this thinner-than-10-nm regime with
first-principles calculations, and demonstrate that the surfaces of thin films modify their electronic structure and intrinsic SHG coefficients.
Our results highlight emerging transition-metal phosphorus
chalcogenides as candidates for nonlinear optics, and 
show that cavity enhancement and surface contributions must be
simultaneously considered for the accurate interpretation of SHG
experiments in vdW semiconductors.

\end{abstract}

\maketitle

\section*{Introduction}
Nonlinear optical processes are key to
many developing technologies, ranging from 
frequency conversion
\cite{wangUltimateefficiencyFrequencyConversion2025}
and quantum light sources
\cite{duttNonlinearQuantumPhotonics2024}
to electro-optic modulation 
\cite{sinatkasElectroopticModulationIntegrated2021}
and photonic computing
\cite{wangLargescalePhotonicComputing2024}.
Unfortunately, these processes are typically
inefficient, requiring high fields, 
long phase-matched interaction lengths, 
or cavity enhancement to be significant 
\cite{boydNonlinearOptics2023,wangUltimateefficiencyFrequencyConversion2025}. 
This inefficiency is a bottleneck for modern integrated photonics, 
where the on-chip interaction
lengths must be small.
Although advances in photonic cavity design
\cite{
    wangUltimateefficiencyFrequencyConversion2025,
    liuH2NonlinearPhotonics2023,
    linNonlinearPhotonicsHighQ2017}
have enabled substantially increased on-chip nonlinear conversion
efficiencies with mature nonlinear materials such as
LiNbO$_3$
\cite{
    wangIntegratedLithiumNiobate2018,
    chenUltraefficientFrequencyConversion2019}, 
SiC
\cite{
    lukin4HsiliconcarbideoninsulatorIntegratedQuantum2020,
    cardenasOpticalNonlinearitiesHighconfinement2015}, 
and III-V compounds
\cite{
    zhaoInGaPQuantumNanophotonic2022,
    liAluminiumNitrideIntegrated2021,
    IntegratedGalliumNitride,
    babouxNonlinearIntegratedQuantum2023}, 
device performance ultimately remains limited by
the intrinsic optical properties of the constituent material.
Consequently, the search for new nonlinear materials is
an active frontier, with the goal of identifying
materials that combine large nonlinear susceptibilities,
low optical loss, electrical tunability,
and compatibility with existing integrated photonic
architectures.

Among the proposed material platforms, van der Waals (vdW) semiconductors
have attracted particular interest due to their electrical tunability,
strong light-matter interactions, and ready integration with silicon
photonics without lattice matching concerns
\cite{autereNonlinearOptics2D2018,xieNonlinearOpticalProperties2024}.
Over the past decade, monolayer transition-metal dichalcogenides (TMDs)
have demonstrated high $\chi^{(2)}$ coefficients and electrical tunability,
establishing vdW semiconductors as promising nonlinear optical media
\cite{
    malardObservationIntenseSecond2013, 
    kumarSecondHarmonicMicroscopy2013,
    autereOpticalHarmonicGeneration2018,
    leNonlinearOpticalCharacteristics2016,
    janischExtraordinarySecondHarmonic2014, 
    seylerElectricalControlSecondharmonic2015, 
    songExtraordinarySecondHarmonic2018, 
    yuGiantNonlinearOptical2021, 
    songSecondHarmonicGeneration2018}. 
However, the 2H-phase TMDs recover inversion symmetry in the bulk,
leading to an oscillatory response for even/odd layer numbers and a loss
of second-order nonlinearity as the layer number increases.
This symmetry constraint has motivated increasing interest in vdW 
materials that remain noncentrosymmetric in the bulk, such as
3R-phase MoS$_2$
\cite{
    zhaoAtomicallyPhasematchedSecondharmonic2016,
    zografCombiningUltrahighIndex2024,
    bileCompactSecondHarmonicGeneration2026,
    tangQuasiphasematchingEnabledVan2024,
    shi3RMoS2BrokenInversion2017}, 
III-VI compounds 
\cite{
    zhouStrongSecondHarmonicGeneration2015, 
    jieLayerDependentNonlinearOptical2015,
    liuEnhancedVerticalSecond2024,
    haoPhaseIdentificationStrong2019, 
    ahmedNonlinearOpticalActivities2022}, 
and transition-metal phosphorus chalcogenides (TMPCs)
\cite{zhuTwodimensionalSemiconductingSnP2Se62023, 
    nagLargeNonResonantInfrared2025}, 
to realize the advantages of vdW materials for $\chi^{(2)}$ applications.

Beyond providing longer interaction lengths, noncentrosymmetric
vdW semiconductors raise a broader question that remains comparatively
unexplored: how does the nonlinear optical response evolve as crystals are thinned
from the bulk to only a few atomic layers?
In particular, the thickness-dependent second harmonic generation (SHG) response 
depends on the interplay of bulk and surface effects as well as intrinsic
modifications of $\chi^{(2)}$ from evolving ionic or electronic structure, 
making it a potential probe of surfaces and evolving material
properties at the few-layer level.
Recent studies have suggested several mechanisms for the observed thickness
dependence in noncentrosymmetric vdW semiconductors, including 
Fabry-Pérot interference plus electronic structure changes in GaSe
\cite{tangLayerFrequencydependentSecond2016},
changes in the stacking order in GaSe
\cite{jieLayerDependentNonlinearOptical2015},
and interference between a strong surface contribution and the bulk $\chi^{(2)}$
in InSe \cite{deckoff-jonesObservingInterplayBetween2016}
and 3R-MoS$_2$ \cite{shi3RMoS2BrokenInversion2017}.
Although these mechanisms are not mutually exclusive, 
existing models generally consider them independently, 
making it difficult to identify the dominant physical origin 
of the thickness dependence in a given material.
A conceptual framework capable of separating optical interference, surface susceptibility, and
intrinsic changes in the nonlinear susceptibility
is therefore needed.

AgCrP$_2$Se$_6$ provides an attractive platform with which to investigate these questions.
It crystallizes in the chiral space group P$3_1$12 (no. 151),
where the chiral ABC stacking breaks inversion symmetry throughout the crystal
and enables bulk electric dipole SHG (Figure \ref{fig:1}(a)) \cite{susnerStructuralMagneticOptical2024a}.
As a recently identified member of the TMPC family,
it could expand the design space for bulk nonlinear vdW semiconductors. 
However, despite growing interest in this class of materials, the nonlinear optical properties
of AgCrP$_2$Se$_6$ remain unexplored.

Here, we combine thickness-dependent SHG measurements,
spectroscopic ellipsometry, and first-principles calculations 
to establish AgCrP$_2$Se$_6$ 
as a bulk nonlinear optical semiconductor and to investigate 
the evolution of its nonlinear response with thickness.
We determine a dominant SHG susceptibility of $\chi_{xxx} = 460$ pm/V 
for 800 nm excitation, 
placing AgCrP$_2$Se$_6$ among the strongest reported bulk nonlinear vdW semiconductors 
at comparable above-gap excitation energies. 
It is comparable to 3R-MoS$_2$ 
($500$ pm/V at above-gap excitation \cite{wagonerSecondharmonicGenerationMolybdenum1998}),
a current material of choice for photonic integration.
Our first-principles calculations indicate
that the SHG susceptibility is robust across a wide wavelength range, including below
the experimentally measured 1.24 eV optical gap.
Of more general importance, we develop a Green's function model
for the thickness dependence 
that simultaneously includes Fabry-Pérot interference and surface susceptibility, enabling
the relative contribution of these two effects to be compared.
We show that the primary experimental signature of surface
susceptibility in AgCrP$_2$Se$_6$ is in samples thinner than 10 nm. 
This provides an alternative interpretation to previously
reported models that hypothesized surface-bulk interference as
the primary explanation for the SHG thickness-dependence
in
InSe
\cite{deckoff-jonesObservingInterplayBetween2016} 
and 3R-MoS$_2$
\cite{shi3RMoS2BrokenInversion2017}.
Finally, we investigate the evolution of the SHG susceptibility  
in few-layer samples with first-principles calculations. These demonstrate
that the nonlinear susceptibility is enhanced by electronic structure
changes from the surface termination and structural relaxation at the surface. 
Together, these results establish AgCrP$_2$Se$_6$ as a promising member
of the vdW semiconductor family for nonlinear photonics and provide
a framework for accurately interpreting thickness-dependent SHG experiments
on this class of materials.

\section*{Results and Discussion}
\subsection*{Measurement of bulk SHG susceptibility}
\begin{figure*}
\includegraphics[width=6.5in]{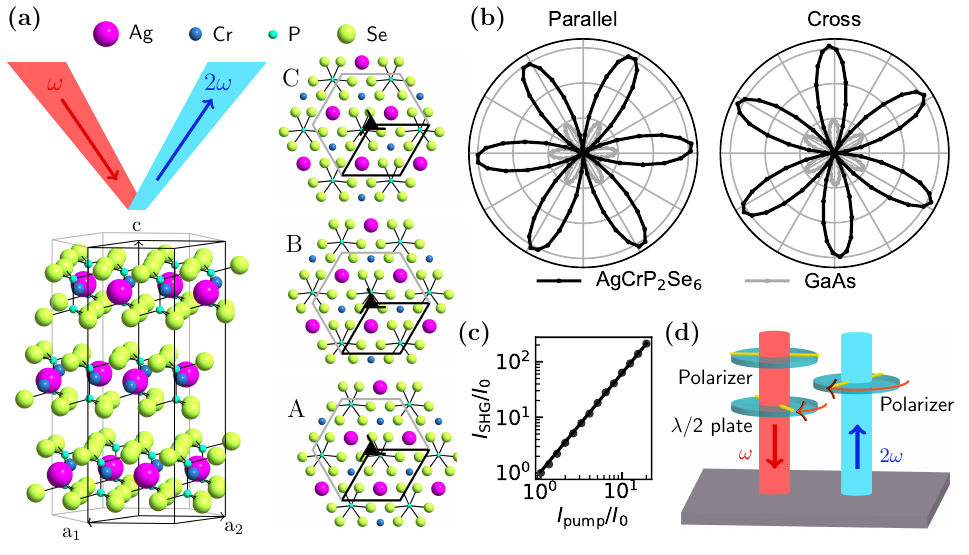}
\caption{
(a) Chiral, ABC-stacked crystal structure of AgCrP$_2$Se$_6$ based on the published x-ray diffraction data
\cite{susnerStructuralMagneticOptical2024a}. 
The threefold screw axis is indicated.
(b) SHG polar patterns for bulk AgCrP$_2$Se$_6$ and GaAs in a normal-incidence
reflection experiment.
(c) Quadratic power dependence of SHG signal in an exfoliated AgCrP$_2$Se$_6$ flake.
Best-fit exponent is 1.77, a 12\% error from the expected 2.
Linearity of the log-log plot indicates that SHG conversion is not
saturating at the laser powers tested, up to 3 mW.
(d) Schematic of the rotational anisotropy SHG setup in parallel configuration.
}
\label{fig:1}
\end{figure*}

We measured the $\chi^{(2)}$ tensor and refractive index of bulk AgCrP$_2$Se$_6$
as a control for our thin flake measurement.
For all SHG experiments in this study, we pump with an 800 nm pulsed laser
and observe 400 nm SHG at room temperature. 
We note that laser power, pulse duration, and focusing
all have a significant impact on nonlinear processes,
so to obtain an accurate estimate of the $\chi^{(2)}$
tensor we compare the SHG intensity of bulk AgCrP$_2$Se$_6$ to 
that of the $\langle111\rangle$ surface of bulk GaAs
in an SHG reflection experiment (Figure \ref{fig:1}(d)).
GaAs is a widely used nonlinear material with an established SHG susceptibility
of $\chi_{xyz}^{\mathrm{GaAs}} = 620$ pm/V at 800 nm 
\cite{bergfeldSecondHarmonicGenerationGaAs2003}.

AgCrP$_2$Se$_6$ crystallizes in the point group $D_3$, which constrains the bulk 
$\chi^{(2)}$ tensor to two independent components: $\chi_{xxx}$ and 
$\chi_{xyz}$ (Supplementary Information). 
We measured $\chi_{xxx}$ 
with a normal-incidence reflection experiment because 
$\chi_{xyz}$ involves out-of-plane fields and does not
contribute in this geometry.
We measured five bulk crystals to control for variations in
surface quality and mounting.
Overall, at normal incidence, AgCrP$_2$Se$_6$ exhibits a C$_3$-symmetric, 
six-lobed polar pattern identical in shape to that of ⟨111⟩ GaAs, 
with an intensity $2.6 \pm 0.4$ times larger (Figure \ref{fig:1}(b)). 

To interpret this result, we note that 
the observed SHG intensity depends not 
only on the magnitude of the $\chi^{(2)}$ coefficient, 
but also on the orientation of the crystal axes
and the transmission of light into and out of 
the sample.
To account for these effects, we reproduced a well-known
formula for SHG reflection in an infinite medium
(Supplementary Information)
\cite{bloembergenLightWavesBoundary1962}:
\begin{equation}
I_{\mathrm{SHG}} \propto 
|\chi^{(2)}_{\mathrm{eff}}|^2
\left|\frac{1}{[n(\omega)+n(2\omega)][n(2\omega)+1]}\right|^2
\left|\frac{2}{1+n(\omega)}\right|^4 I_{\mathrm{pump}}^2
\label{eqn:bulk comparison}
\end{equation}
Here, $n(\omega)$ is the complex refractive index and
$\chi^{(2)}_{\mathrm{eff}}$ encodes the polar pattern.
For a parallel polar pattern with incident
polarization angle $\theta$, in our geometry
$\chi^{(2)}_{\mathrm{eff}} = \chi_{xxx}^{\mathrm{ACPSe}}\cos(3\theta)$ 
for AgCrP$_2$Se$_6$ and 
$\chi^{(2)}_{\mathrm{eff}} = \sqrt{\frac23}\chi_{xyz}^{\mathrm{GaAs}}\cos(3\theta)$
for GaAs (Supplementary Information).


Since the reflected SHG intensity is highly
sensitive to the index of refraction, we
performed spectroscopic ellipsometry on AgCrP$_2$Se$_6$
for the above-gap wavelength range 300--1000 nm
(Supplementary Information). From the refractive index data and Equation \ref{eqn:bulk comparison}, we expect 
$I_{\mathrm{SHG}}^{\mathrm{ACPSe}}/I_{\mathrm{SHG}}^{\mathrm{GaAs}} 
= (4.76 \pm 0.9)
\left|\chi_{xxx}^{\mathrm{ACPSe}}/\chi_{xyz}^{\mathrm{GaAs}}\right|^2$.
The error is estimated by assuming an uncorrelated error of $\pm0.1$ for the real and imaginary parts of the refractive index for both wavelengths and materials. With
the established value $\chi_{xyz}^{\mathrm{GaAs}} = 620$ pm/V and
the measured 
$I_{\mathrm{SHG}}^{\mathrm{ACPSe}}/I_{\mathrm{SHG}}^{\mathrm{GaAs}} = 2.6 \pm 0.4$, 
we estimate
$\chi_{xxx} = 460 \pm 60$ pm/V for AgCrP$_2$Se$_6$ at this wavelength. 
We note that our
measurement refers to the modulus of $\chi_{xxx}$; it does not distinguish
its complex phase.
Finally, we measure $\chi_{xyz}$ of AgCrP$_2$Se$_6$ with an off-normal-incidence SHG reflection 
experiment (Supplementary Information). We find that 
$\chi_{xyz}/\chi_{xxx} = -0.11 \pm 0.16$, so $\chi_{xyz}$ is insignificant 
compared to $\chi_{xxx}$.

\subsection*{Thickness dependence of SHG and cavity enhancement}
\begin{figure*}
\includegraphics[width=6.5in]{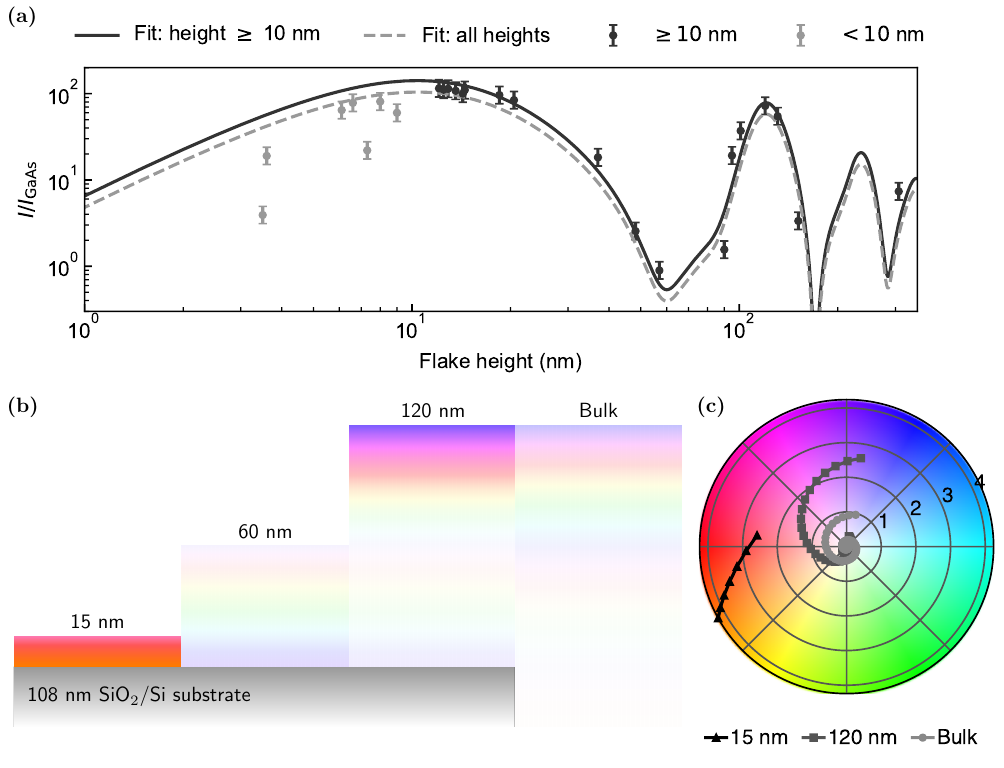}
\caption{
(a) SHG intensity for thin exfoliated flakes compared to bulk $\langle111\rangle$ GaAs.
Prediction lines are for the best fit
on all samples
($\chi_{xxx}^{\mathrm{ACPSe}} = 0.85\chi_{xyz}^{\mathrm{GaAs}}$)
and for the best fit on samples
thicker than 10 nm
($\chi_{xxx}^{\mathrm{ACPSe}} = 0.99\chi_{xyz}^{\mathrm{GaAs}}$).
(b) Illustration of $E_{\mathrm{rad}}(2\omega)$ contribution (amplitude and phase)
at each layer in the flake. See $\textit{c}$ for color scale.
(c) Comparison of $E_{\mathrm{rad}}(2\omega)$ contributions per layer for 15 nm,
120 nm, and bulk AgCrP$_2$Se$_6$. Points are drawn for each $2.0$ nm unit cell.
}
\label{fig:2}
\end{figure*}

To determine the thickness dependence of SHG in AgCrP$_2$Se$_6$,
we performed normal-incidence SHG reflection measurements on 
exfoliated flakes ranging in thickness from 3 to 300 nm on a
SiO$_2$/Si substrate. We measured a SiO$_2$ thickness of 108 nm
with spectroscopic ellipsometry.
To ensure consistency with respect to laser power variations and focusing,
a $\langle111\rangle$ GaAs control sample was measured before each flake
and we recorded the ratio of the SHG intensities $I_{\mathrm{flake}}/I_{\mathrm{GaAs}}$
in the same way as the bulk samples.
The SHG intensity of AgCrP$_2$Se$_6$ varies with thickness by two orders of magnitude (Figure \ref{fig:2}(a)), with prominent
peaks centered at 12 nm and 120 nm. 
For flakes with a thickness close to these peaks, 
the conversion efficiency is substantially higher than in the bulk:
the experimental maximum is measured from a 12.1-nm-thick sample, with $I_{\mathrm{flake}}/I_{\mathrm{GaAs}} = 115$. For this 12 nm flake, the conversion efficiency is increased by  44 times from the bulk crystal.

We study the thickness dependence with a simple
electromagnetic plane wave model.
We use a Green's function method first developed 
for nonlinear optics by Sipe in 1987
\cite{sipeNewGreenfunctionFormalism1987,
coteSimpleMethodCalculating2003,
javurekAnalyticalModelSurface2019}
as an equivalent alternative to the more common boundary condition approach first derived
by Bloembergen and Pershan in 1962
\cite{bloembergenLightWavesBoundary1962}
and recently used to model the thickness dependence of the SHG in GaSe \cite{tangLayerFrequencydependentSecond2016}.
The Green's function approach is advantageous for noncentrosymmetric
vdW semiconductors
because it has a straightforward physical interpretation in terms of
radiation from individual layers (Fig. \ref{fig:2}b,c) 
and can be naturally extended to include surface effects as discussed below.

The model has three steps: propagation of 
the first harmonic wave $E(z,\omega)$
into the sample, generation of electric dipole moment 
$P(z,2\omega)$, and radiation of $E_{\mathrm{rad}}(2\omega)$ out of the sample.
Here, $z$ is the out-of-plane direction and the fields are assumed to have
no $x,y$ dependence.
The model is fully rederived in the Supplementary
Information, but the salient feature is that each layer of the material
contributes individually to the radiated field, with a Green's function
coefficient $G(z)$:
\begin{equation}
    E_{\text{rad}}(2\omega) = 
    \int_{z\in \text{sample}}\mathrm{d}z\ 
    G(z)\epsilon_0\chi^{(2)}_{\text{eff}}E(z,\omega)^2
    \label{eqn:layer interference}
\end{equation}

The physical picture is that each
layer of the material independently contributes to the radiated field with some
amplitude and phase specified by Equation \ref{eqn:layer interference}.
Figure \ref{fig:2}(b) and $\ref{fig:2}$(c) illustrate the amplitude and phase of the contribution
per layer for 15 nm, 60 nm, 120 nm, and bulk samples. 
Inspection of the figures shows that there are two qualitative effects that produce
the thickness dependence. First, the magnitude of $E(z,\omega)$ is enhanced by
reflections in the cavity.
For example, in an 11-nm-thick sample constructive interference of several
reflections makes $|E(z,\omega)|^2$ 
5.4 times larger on average than $|E(\omega)|^2$ at the surface of the bulk crystal.
This means that the contribution per layer is greater.

Second, each layer of the material contributes to the radiated field with
a phase that varies quickly with depth below the surface 
(the coherence length is $9.7$ nm), so in thicker samples there is destructive interference between the many layer contributions. 
For example, in a bulk sample 
the SHG intensity predicted by Equation \ref{eqn:layer interference} is approximately $5.2\%$
of what it would be if all layers contributed perfectly in-phase.
The reason for this is that many layers of the bulk contribute
with opposite phase to $E_{\text{rad}}(2\omega)$ (Figure \ref{fig:2}(c)).
Conversely, thicknesses near the peak of SHG intensity such as 15 nm and 120 nm
have a greater degree of constructive interference between layers (Figure \ref{fig:2}(c)).
Overall, the SHG intensity is high where the contribution per layer has a large
magnitude and the layers interfere constructively.

We find that this electromagnetic model reproduces the
thickness dependence of SHG in AgCrP$_2$Se$_6$ from 10 nm to 300 nm, 
with predicted peaks at 10.0 nm and 120.6 nm that nearly
match the data (Figure \ref{fig:2}(a)).
These peaks are reproduced with zero adjustable parameters,
relying only on the index of refraction and SiO$_2$ thickness measured
in our ellipsometry experiment.
However, when we include $\chi_{xxx}$ as a fitting parameter to best
match the scale of the data,
we find $\chi_{xxx} = 0.85\chi_{xyz}^{\mathrm{GaAs}}$ or $527$ pm/V,
which is $15\%$ above the value inferred from bulk measurements.
We believe this difference comes from features
not considered in the model such as
higher surface quality and flatness in exfoliated samples.
Nevertheless, the qualitative correspondence between experiment and
this simple model indicates that optical interference is the primary
explanation for the thickness dependence of SHG in AgCrP$_2$Se$_6$.

\subsection*{Surface contribution}

Although the Green's function approach 
successfully describes the SHG thickness-dependence, 
bulk-surface interference has also been suggested as
the primary explanation for the thickness-dependent SHG in InSe
\cite{deckoff-jonesObservingInterplayBetween2016} 
and 3R-MoS$_2$
\cite{shi3RMoS2BrokenInversion2017}.
Here, we develop the layer interference and surface-bulk interference
effects within the same model,
and clarify where the surface effect is and is not
important for the SHG thickness-dependence.

\begin{figure*}
\includegraphics[width=6.5in]{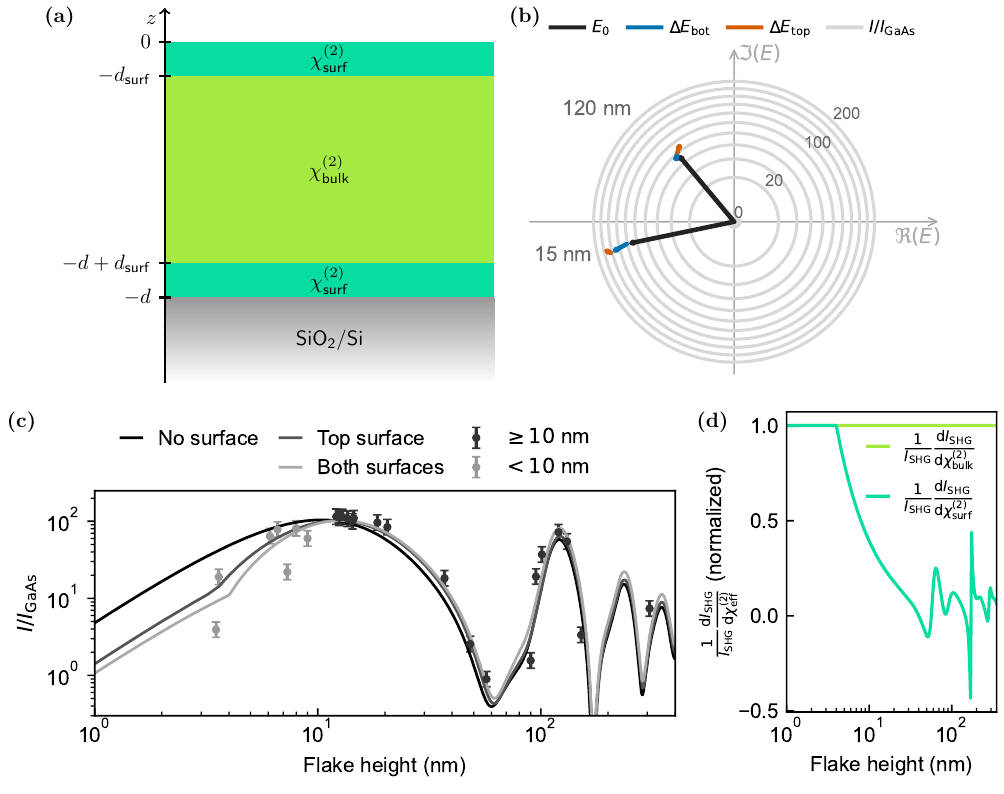}
\caption{
(a) Illustration of our implementation of the surface effect hypothesis, 
in which the variation of $\chi^{(2)}$ from the bulk is taken to be
nonzero only within the top and bottom $d_{\mathrm{surf}}$ (here the 2.0 nm unit cell).
In this region, it takes the constant value 
$\chi^{(2)}_{\mathrm{surf}} = \chi^{(2)}_{\mathrm{bulk}} + \Delta\chi^{(2)}_{\mathrm{surf}}$.
(b) Illustration of the expected change in $I/I_{\mathrm{GaAs}}$ for 
$\Delta\chi^{(2)}_{\mathrm{surf}} = \chi^{(2)}_{\mathrm{bulk}}$. Electric field vectors from
the zero surface effect contribution ($E_0$), the top surface ($\Delta E_{\mathrm{top}}$),
and the bottom surface ($\Delta E_{\mathrm{bot}}$) are added in the complex plane.
(c) Best fit of surface effect model to thickness-dependent SHG in AgCrP$_2$Se$_6$ with and without surface effect.
(d) Relative impact of perturbations in $\chi^{(2)}_{\mathrm{bulk}}$
and $\chi^{(2)}_{\mathrm{surf}}$ on the observed SHG
intensity.
}
\label{fig:3}
\end{figure*}

In the Green's function approach, modeling a surface
susceptibility is natural:
we simply allow $\chi^{(2)}_{\text{eff}}$
to vary with $z$.
\begin{equation}
E_{\text{rad}}(2\omega) = 
\int_{z\in \text{sample}} \text{d}z\ 
G(z)\epsilon_0\chi^{(2)}_{\text{eff}}(z)E(z,\omega)^2
\label{eqn:varying chi2}
\end{equation}
In this formulation, we model the surface effect by allowing $\chi^{(2)}_{\mathrm{eff}}(z)$
to deviate near the surface. We assume that the susceptibility returns to its
bulk value on length scales relevant to the cavity interference; in other words, 
$\Delta\chi^{(2)}_{\mathrm{eff}}(z) \equiv \chi^{(2)}_{\mathrm{eff}}(z)-\chi^{(2)}_{\mathrm{bulk}}$ 
is only nonzero where $z\approx z_{\mathrm{surf}}$ and
$E(z,\omega) \approx E(z_{\mathrm{surf}},\omega)$. In practice, we consider the average
$\Delta \chi^{(2)}_{\mathrm{eff}}(z)$ over the surface region: 
\begin{equation}
d_{\mathrm{surf}}\Delta\chi^{(2)}_{\mathrm{surf}} 
\equiv 
\int_{z\in\mathrm{surface}} \mathrm{d}z\ 
\Delta\chi^{(2)}_{\mathrm{eff}}(z)
\label{eqn:delta chi2surf definition}
\end{equation}
We take $d_{\mathrm{surf}}=2.0$ nm, the height of one three-layer unit cell,
for concreteness (Figure \ref{fig:3}(a)). 
Then, Equation \ref{eqn:varying chi2}
specifies a contribution to $E_{\mathrm{rad}}(2\omega)$ from
$\Delta \chi^{(2)}_{\mathrm{surf}}$ at the top ($\Delta E_{\mathrm{top}}$)
and bottom ($\Delta E_{\mathrm{bot}}$) surface for a sample of
thickness $d$:
\begin{eqnarray}
\Delta E_{\mathrm{top}} &=& 
G(0)\epsilon_0\Delta\chi^{(2)}_{\mathrm{surf}} d_{\mathrm{surf}} E(0,\omega)^2 \\
\Delta E_{\mathrm{bot}} &=& 
G(-d)\epsilon_0\Delta\chi^{(2)}_{\mathrm{surf}} d_{\mathrm{surf}} E(-d,\omega)^2
\label{eqn:delta E surf}
\end{eqnarray}

To understand the impact of these surface fields on the thickness-dependent SHG
intensity, we consider the interference with $E_0$, the value of
$E_{\mathrm{rad}}(2\omega)$ in the case of zero surface effect.
In particular, if $\Delta E_{\mathrm{top}}$ and  $\Delta E_{\mathrm{bot}}$
are small compared to $E_0$,
\begin{eqnarray}
    I &\propto& |E_0 + \Delta E_{\mathrm{top}} + \Delta E_{\mathrm{bot}}|^2 \\
    &\approx& 
    I_0 + 
    2|E_0||\Delta E_{\mathrm{top}}|\cos(\delta_{\mathrm{top}}) +
    2|E_0||\Delta E_{\mathrm{bot}}|\cos(\delta_{\mathrm{bot}})
    \label{eqn:surf interference}
\end{eqnarray}
Here, $\delta_{\mathrm{top}}$ ($\delta_{\mathrm{bot}}$) is the phase difference between $E_0$ and $\Delta E_{\mathrm{top}}$ ($\Delta E_{\mathrm{bot}}$).
Equation \ref{eqn:surf interference} shows that the contribution of a surface
effect to the SHG intensity depends on the interference of 
$\Delta E_{\mathrm{top}}$ and $\Delta E_{\mathrm{bot}}$ with $E_0$. 
In turn, $\Delta E$ is determined by the strength
of the first harmonic field $E(z,\omega)$ and the Green's
function weight for the radiated field $G(z)$ at the surface
(Equation \ref{eqn:delta E surf}).
We visualize the interference
for 15 nm and 120 nm AgCrP$_2$Se$_6$ in Figure \ref{fig:3}(b).

In AgCrP$_2$Se$_6$, we find that
the surface susceptibility correction is primarily impactful for
samples thinner than 10 nm.
Figure \ref{fig:3}(c)
shows that when surface effect is not
included, there is a much more rapid decrease in the
measured SHG intensity of samples thinner than 10 nm
than the prediction of the model.
However, with the best-fit susceptibilities $\chi^{(2)}_{\mathrm{bulk}} = 1.06\chi_{xyz}^{\mathrm{GaAs}}$
and $\Delta \chi^{(2)}_{\mathrm{surf}} = -0.66\chi_{xyz}^{\mathrm{GaAs}}$ of the surface model,
the prediction better matches this below-10-nm anomaly. 
In other words, an intrinsically
reduced surface susceptibility could explain the suppression
of SHG intensity in the thinnest samples. 

An alternative hypothesis is that the top surface in contact with the air
is oxidized or otherwise
degraded by environmental exposure, 
leading to a suppression of SHG intensity in the below-10-nm regime.
We explore this possibility by hypothesizing some $\Delta \chi^{(2)}_{\mathrm{surf}}$
at the top surface, with zero surface effect at the bottom surface and
variable $d_{\mathrm{surf}}$. 
This qualitatively fits the data as well as the intrinsic surface model
(Figure \ref{fig:3}(c)), with best-fit susceptibilities
$\chi^{(2)}_{\mathrm{bulk}} = 0.95\chi_{xyz}^{\mathrm{GaAs}}$,
$\Delta \chi^{(2)}_{\mathrm{surf}} = -0.99\chi_{xyz}^{\mathrm{GaAs}}$,
and $d_{\mathrm{surf}} = 1.75$ nm. 
The physical meaning of this fitting is
that the top 1.75 nanometers of the sample are essentially inactive for SHG.

Although surface effects
have explanatory power for samples thinner than 10 nm,
they have minimal impact on
samples thicker than this cutoff. 
Figure \ref{fig:3}(c) shows that the best fits with and without surface effect
are almost identical for flakes thicker than 10 nm, the main
difference being a scaling factor. 
This finding is further reinforced in Figure \ref{fig:3}(d),
in which we plot the fractional change 
in the SHG intensity upon adjusting $\Delta\chi^{(2)}_{\mathrm{surf}}$ or $\chi^{(2)}_{\mathrm{bulk}}$.
We find that the peak half-maximum region of this sensitivity
to surface susceptibility is between 0 and 7.8 nm.
Overall, our model shows that the primary experimental signature
of surface SHG in noncentrosymmetric vdW semiconductors is in 
samples thinner than 10 nm.
This provides an alternative interpretation to previous bulk-surface
interference models which did not account for cavity interference
\cite{deckoff-jonesObservingInterplayBetween2016,shi3RMoS2BrokenInversion2017}.

\subsection*{DFT studies of the SHG thickness dependence}

Although a reduced surface susceptibility rationalizes the below-10-nm
suppression of SHG intensity in our experiment, it is unclear
whether this is due to an intrinsic effect or surface damage.
A change in the stacking order or a breakdown of our minimal
electromagnetic model in this limit could also produce the
apparent anomaly.
In previous studies, a suppression of SHG in few-layer samples 
was also observed in the noncentrosymmetric vdW semiconductors InSe 
\cite{haoPhaseIdentificationStrong2019} 
and GaSe 
\cite{tangLayerFrequencydependentSecond2016,
jieLayerDependentNonlinearOptical2015}.
These results were explained by either a structural transition
\cite{jieLayerDependentNonlinearOptical2015}
or intrinsic electronic structure evolution
\cite{tangLayerFrequencydependentSecond2016}.
Due to these uncertainties, 
we turn to first-principles calculations
to gain a more direct perspective on the evolution
of the susceptibility in pristine few-layer samples.

\begin{figure*}
    \centering
    \includegraphics[width=0.9\linewidth]{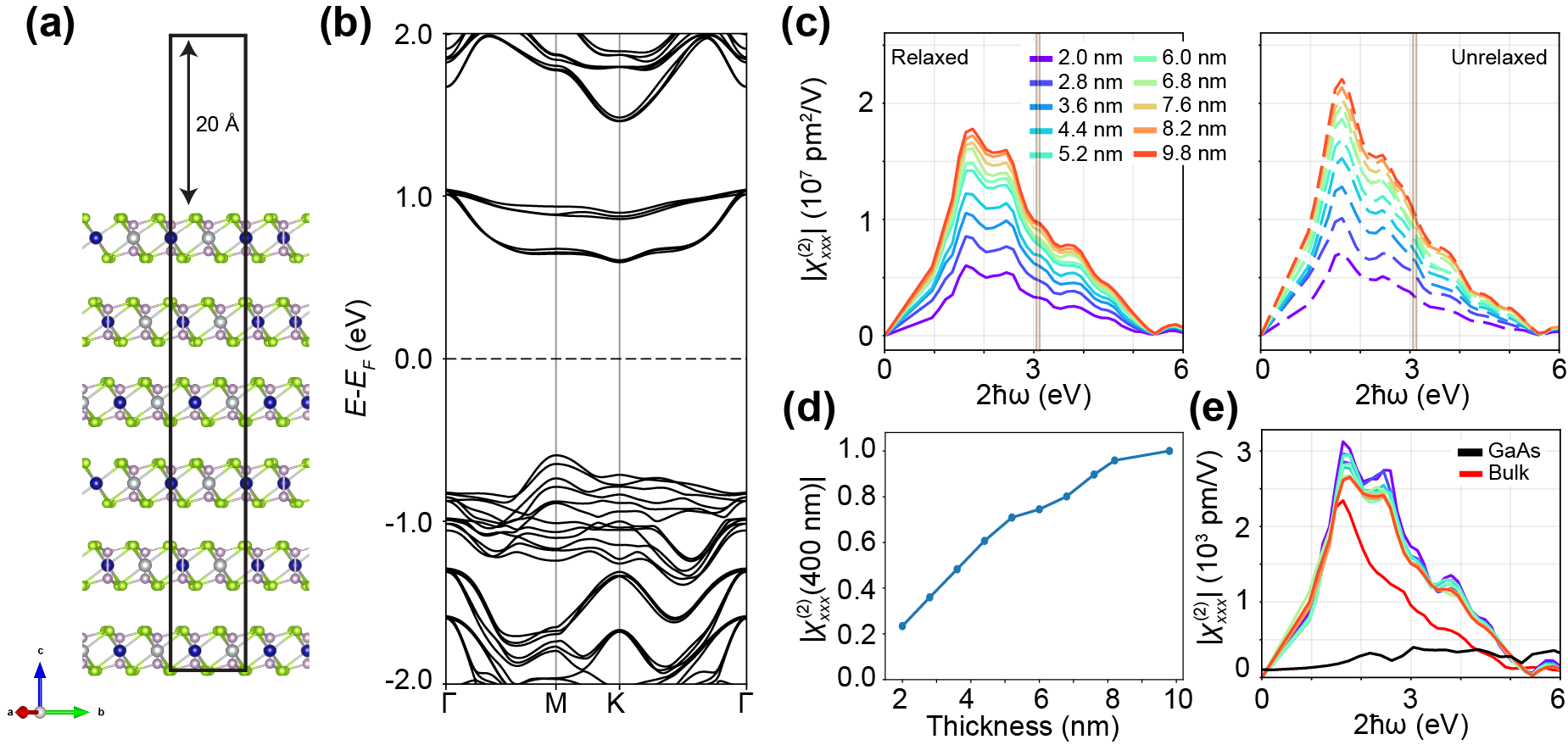}
\caption{
First-principles analysis of bulk and slab SHG response in AgCrP$_2$Se$_6$.
(a) Side view of a 4-nm-thick slab of AgCrP$_2$Se$_6$.
(b) Electronic band structure of bulk AgCrP$_2$Se$_6$ after applying a 0.50~eV scissor correction, yielding a band gap of approximately 1.24~eV.
(c) Calculated second-order susceptibility spectra for (left) bulk AgCrP$_2$Se$_6$ (Bulk), slab AgCrP$_2$Se$_6$ (2-9.8 nm), and GaAs and (right) unrelaxed (dotted line) slab AgCrP$_2$Se$_6$ (2-9.8 nm). The vertical marker denotes the experimental second-harmonic photon energy $2\hbar\omega \approx 3.1$ eV. 
(d) Calculated second-order susceptibility at 
second harmonic wavelength 
$\lambda = 400$ nm normalized
with respect to the thickness of the slab.
(e) Effective volumetric susceptibility of the relaxed slabs, obtained by dividing the sheet susceptibility by the effective slab thickness, compared with periodic bulk AgCrP$_2$Se$_6$ (red) and GaAs (black). Slab colors follow the thickness legend in (c).
}
    \label{fig:dft_shg}
\end{figure*}

To simulate the thickness-dependence of SHG susceptibility in
AgCrP$_2$Se$_6$, we calculated the nonlinear optical response of periodic bulk AgCrP$_2$Se$_6$ and slabs with 
thicknesses between 2 and 10 nm with DFT. Bulk and slab structures are shown in Figures \ref{fig:1}(a) and~\ref{fig:dft_shg}(a). For all the slab structures, we included a 20~\AA\ vacuum region. We first calculated the electronic structure of bulk AgCrP$_2$Se$_6$, obtaining an uncorrected DFT band gap of approximately 0.74~eV, consistent with the previous theoretical report \cite{susnerStructuralMagneticOptical2024a}. Because this value is smaller than the experimentally reported band gap of approximately 1.24 eV 
\cite{susnerStructuralMagneticOptical2024a}
(confirmed in this study by spectroscopic optical
transmission measurements discussed in the Supplementary Information), 
we applied a rigid scissor shift of 0.50~eV to the conduction bands. The corrected band structure shown in Figure~\ref{fig:dft_shg}(b) therefore has a band gap of approximately 1.24~eV, and the same correction was used in the subsequent nonlinear optical calculations.
At the experimental photon energy, both the bulk and slab susceptibilities exceed that of the simulated GaAs, supporting our experimental conclusion that AgCrP$_2$Se$_6$ possesses a large intrinsic second-order nonlinear response.

For the slab calculations, to remove the dependence on the vacuum volume we converted the supercell susceptibility $\chi_{\mathrm{SC}}^{(2)}$ into a sheet susceptibility, $\chi_{\mathrm{sheet}}^{(2)}=L_z\chi_{\mathrm{SC}}^{(2)}$, where $L_z$ is the out-of-plane supercell length including vacuum. 
The spectra exhibit similar overall profiles, while their magnitudes increase with slab thickness (Figure \ref{fig:dft_shg}(c)).
At the experimental second-harmonic photon energy, $2\hbar\omega\approx3.1$~eV, the calculated sheet susceptibility increases monotonically with slab thickness (Figure \ref{fig:dft_shg}(d)). This increase qualitatively parallels the rise in the measured SHG intensity over the ultrathin thickness range in Figure \ref{fig:3}(c).
To identify a possible surface effect from these calculations, we first test whether structural relaxation at the surface layers changes
the susceptibility of the simulated slabs.
We compare the sheet susceptibility spectra of fully relaxed slabs
with those of unrelaxed slabs constructed from the bulk geometry in Figure ~\ref{fig:dft_shg}(c).
The relaxed and unrelaxed calculations show the same systematic thickness-dependent trend, with small changes upon relaxation. 
Thus, atomic relaxation
at the surface slightly modifies 
the susceptibility, implying that there is a small surface SHG due to structural relaxation.

In addition, to examine the surface SHG from electronic structure contributions, we compute the effective volumetric susceptibility of the relaxed thin slabs.
Figure \ref{fig:dft_shg}(e) compares the thickness-averaged slab susceptibility, $\overline{\chi}^{(2)}=\chi_{\mathrm{sheet}}^{(2)}/d_{\mathrm{eff}}$, with the periodic bulk response. Here, $d_{\mathrm{eff}}$ is the effective material thickness of each slab. 
The thickness-dependence of this volumetric response provides a useful perspective on the surface contribution. Relative to a bulk reference, the slab response can be written as
\begin{equation}
\overline{\chi}^{(2)}(d_{\mathrm{eff}}) = \chi_{\mathrm{bulk}}^{(2)} + \frac{\Delta\chi_{\mathrm{sheet}}^{(2)}(d_{\mathrm{eff}})}{d_{\mathrm{eff}}}
\end{equation}
Here, $\Delta\chi_{\mathrm{sheet}}^{(2)}=\chi_{\mathrm{sheet}}^{(2)}-d_{\mathrm{eff}}\chi_{\mathrm{bulk}}^{(2)}$ denotes the excess sheet response. 
For sufficiently thick slabs with electronically independent surfaces, this excess response is expected to approach the sum of the top- and bottom-surface contributions.

The effective volumetric susceptibility is moderately enhanced in the thinnest slabs and generally decreases with increasing thickness. 
The thicker slab spectra become closely spaced, although a substantial difference from the periodic bulk response remains within the calculated range.
This suggests an enhanced surface susceptibility, since the thinnest
slabs have a greater surface to bulk ratio.
Overall, our simulations show that
electronic structure changes at the surface result in 
2--10 nm slabs with higher
volumetric susceptibility than the periodic bulk.
Our first-principles calculations support an enhanced
surface susceptibility, driven by electronic structure
changes from the surface termination and structural relaxation.

\begin{figure*}
\includegraphics{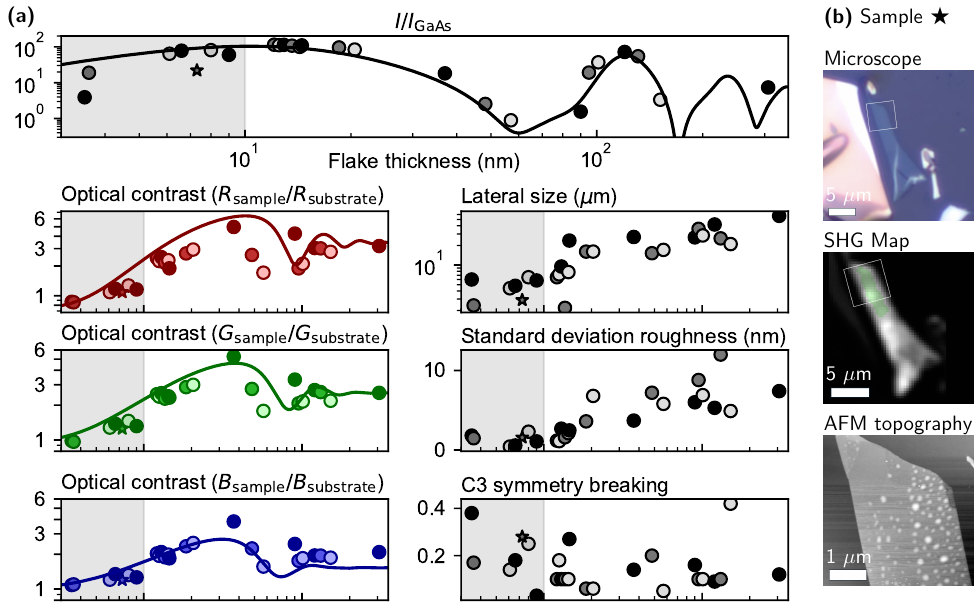}
\caption{
(a) Control variables (optical contrast, lateral size,
surface roughness, and C$_3$ symmetry breaking) for the SHG
thickness dependence. Of these, optical contrast
correlates most strongly with the suppression below 10 nm.
Fit line for SHG intensity is the best-fit bulk $\chi^{(2)}$ to
the Green's function model, with no surface effect.
Fit lines for the optical contrast are calculated with zero
free parameters, as described in the Supplementary Information.
(b) Optical microscope, SHG mapping, and AFM topography images
of the starred flake in (a). The green-highlighted region of the SHG
map was the part of the sample included in the intensity measurement.
}
\label{fig:5}
\end{figure*}

Of the several possible explanations for the below-10-nm SHG suppression in our
experiment, our first-principles calculations rule out an intrinsically reduced
surface susceptibility. We examine finite lateral size, surface roughness,
and the structural transition hypothesis in Figure \ref{fig:5}(a).
We find the lateral size with optical microscopy, measure the surface roughness
with atomic force microscopy (Figure \ref{fig:5}(b)), 
and probe a possible structural transition
by examining C$_3$ symmetry breaking in the SHG polar pattern.
For a more thorough discussion of the methodology of these controls, please see the
Supplementary Information.
As Figure \ref{fig:5}(a) shows, there is no significant correlation between the SHG
suppression and these three controls. 
However, we do observe a slight suppression in the optical
contrast of below-10-nm flakes, supporting a weakened optical response
(Figure \ref{fig:5}(a)).
Therefore, we propose that the most likely explanation for 
the below-10-nm anomaly is a degraded top surface, perhaps due to oxidation. 
This degradation would be sample-dependent, which could explain the considerable variance in the suppression between samples of similar thickness. 
A degraded top surface is naturally described by the Green's function method,
and fits the data well
(Figure \ref{fig:3}(c)).

\subsection*{Conclusion}

Overall, we find that the giant second harmonic
generation in thin films of AgCrP$_2$Se$_6$ is due
to cavity enhancement combined with a strong bulk SHG
susceptibility $\chi_{xxx} = 460 \pm 60$ pm/V.
We adapt the Green's function method for nonlinear optics 
to the case of SHG in noncentrosymmetric van der Waals semiconductors,
and show that the two-order-of-magnitude SHG intensity
variation with thickness primarily comes from cavity enhancement. 
Further, we develop a framework for surface susceptibility combined with this
layer interference, 
and show that the surface SHG primarily impacts samples
thinner than 10 nm.
Finally, we use first-principles calculations to corroborate
our experimental $\chi_{xxx}$ measurement and directly investigate
the below-10-nm susceptibility evolution. We find that $\chi_{xxx}$ is robust
over a wide wavelength range, and that the surfaces enhance
the SHG susceptibility of slabs in this thickness regime, driven by
electronic structure changes from the surface termination and structural relaxation.
The below-10-nm suppression is most likely due to 
sample-dependent damage at the top surface.
Our work highlights the potential of emerging TMPC-family materials
for nonlinear optics, and provides a framework
for interpreting the SHG thickness dependence that accounts
for layer interference and surface effect, of relevance to further
studies on noncentrosymmetric vdW semiconductors. 
Promising directions for future work include
quantitatively estimating the surface susceptibilities,
probing the structure of few-layer samples with transmission electron
microscopy,
and identifying the spatial 
distribution of the SHG susceptibility in first-principles calculations.

\section*{Methods}
\subsection*{Material growth}
We synthesized AgCrP$_2$Se$_6$ through combining Ag foil (Johnson Matthey, 99.99\%), Cr powder (Aldrich, $>99.5\%$, reduced in flowing H$_2$ at 300$^\circ$C prior to use), Se shot (Alfa Aesar Puratronic, 99.999\%), and P lumps (Alfa Aesar Puratronic, 99.999\%) together with \textasciitilde100 mg of I$_2$ (Alfa Aesar ACS, 99.8\%) in a sealed quartz ampule of 20 cm length, 14 mm ID and 19 mm OD under vacuum. We then reacted the mixture at 650 $^\circ$C for 200 h to drive the reaction to completion. We collected the micaceous platelets out of the ampoule after the reaction and performed chemical analysis with a Hitachi TM 4000 Plus SEM mated with an Oxford Aztec One Xplore30 Compact EDS system. We performed structural analysis with a Malvern PanAlytical Empyrean X-ray Diffractometer with Cu K$\alpha$ radiation.

\subsection*{Thin flake exfoliation}
Thin flakes of AgCrP$_2$Se$_6$ were mechanically exfoliated
on a SiO$_2$/Si substrate by the Scotch tape method.
The substrate was prepared by O$_2$ plasma treatment in a PE-25-LF plasma etcher (Plasma Etch Inc.).
Flakes from several different chips were used, but all chips
had the same nominal SiO$_2$ thickness.

\subsection*{Second harmonic generation measurements}
SHG measurements were performed with a Vitara-T Modelocked
Ti:S laser (Coherent). The center wavelength was 800 nm,
and the pulse width before dispersion was 17 fs.
Bulk samples and their GaAs references were measured with a 10x objective, and
thin flakes and their GaAs references were measured with a 50x objective (spot size 2 $\mu$m).
Laser power was kept below 1 mW, corresponding to 
an average intensity of $3.2\times10^4$ W/cm$^2$ for the
2 $\mu$m laser spot.
Log-log SHG intensity versus incident power in exfoliated AgCrP$_2$Se$_6$ flakes was linear for up to 3 mW of incident power,
so the $\leq1$ mW laser power did not saturate the SHG conversion.
SHG signal at 400 nm was collected with a photomultiplier tube
(Hamamatsu H10721P-210). In samples thinner than 10 nm with small lateral size,
the SHG intensity was mapped and the reported intensity was the
average over regions far enough from the edge where there was no reduction in
intensity.

\subsection*{Ellipsometry measurement}
We performed spectroscopic ellipsometry on
five exfoliated flakes of AgCrP$_2$Se$_6$
ranging in thickness from 7 to 196 nm.
We used the Accurion EP4 system (Park Systems) for these measurements. 
The measured data were analyzed using the EP4 model and 
DataStudio software provided by the EP4 system.
The ellipsometry result is discussed
in the Supplementary Information.

\subsection*{Bandgap measurement}
To estimate the bandgap of AgCrP$_2$Se$_6$, we performed
spectroscopic optical transmission measurements
on two bulk flakes
with a CRAIC microspectrophotometer. 
A 40x objective lens was used, with a spot size of 6.1 $\mu$m.
We performed a Tauc-type analysis on the transmission data
to estimate the bandgap
(Supplementary Information).

\subsection*{Atomic force microscopy thickness measurement}
Flake thickness was measured by tapping mode topographic imaging in a Vero (Asylum Research) atomic force microscope. 
We verified the measurements with spectroscopic ellipsometry
on five samples, and found that
the thicknesses measured by the two methods agreed to within 10\%
(Supplementary Information).

\subsection*{First-principles calculations}
First-principles calculations were performed within density functional theory (DFT)~\cite{hohenbergInhomogeneousElectronGas1964, kohnSelfConsistentEquations1965} using the Quantum ESPRESSO package~\cite{giannozziQUANTUMESPRESSO2009}. Exchange--correlation effects were treated using the Perdew--Burke--Ernzerhof (PBE) functional within the generalized gradient approximation (GGA)~\cite{perdewGeneralizedGradientApproximation1996}. The initial crystal structure of AgCrP$_2$Se$_6$ was taken from Ref.~\cite{susnerStructuralMagneticOptical2024a} and fully relaxed prior to the electronic-structure calculations. Self-consistent calculations employed $12\times12\times4$ and
$12\times12\times1$ $k$-point meshes for the bulk and slab structures, respectively. The frequency-dependent second-order nonlinear optical susceptibility, $\chi^{(2)}(-2\omega;\omega,\omega)$, was evaluated following the methodology of Wang and Qian~\cite{wangGiantOpticalSecond2017}. Brillouin-zone integrations for the second-harmonic generation (SHG) response were performed using denser $40\times40\times10$ and $40\times40\times1$ $k$-point meshes for the bulk and slabs, respectively.

\section*{Acknowledgements}
S.G.M. and L.W. acknowledge support from the Office of Naval Research under Grant No. N00014-24-1-2064  and from the Kaufman Foundation under the award number KA2025-151542. 
This research was partially supported by NSF through the University of Pennsylvania Materials Research Science and Engineering Center (MRSEC) (DMR-2309043) for use of the shared atomic force microscopy facility. B.K. and A.M.R. acknowledge support from the U.S. Department of Energy, Office of Science, Basic Energy Sciences, under Award No. DE-SC0024942. Computational support was provided by the National Energy Research Scientific Computing Center (NERSC), a U.S. Department of Energy, Office of Science User Facility located at Lawrence Berkeley National Laboratory, operated under Contract No. DE-AC02-05CH11231. D.J. and B.C. acknowledge funding support from the Office of Naval Research Metamaterials program grant numbers: N00014-24-1-2131 and N00014-26-1-2124. Research at Yonsei University by H.K. and J.H.K. was supported by the National Research Foundation of Korea (NRF) funded by the Korean government (MSIT) under grants RS-2026-25508298 and RS-2026-25608604, the latter through the Science and Technology Human Resource Development Program. Synthesis and characterization of the 2D materials by M.A.S. were performed at the United States Air Force Research Laboratory, Foundational Technologies Directorate, under the Air Force Office of Scientific Research (AFOSR) grant LRIR 26RXCOR010.

\bibliography{citations/citations}

\newpage

\end{document}